\documentclass[10pt,letterpaper,twocolumn]{article}

\usepackage[T1]{fontenc}
\usepackage{lmodern}
\usepackage[letterpaper,textwidth=516pt,textheight=670pt,centering]{geometry}
\usepackage{microtype}
\usepackage{xcolor}
\usepackage{amsmath,amssymb}
\usepackage{graphicx}
\usepackage{tikz}
\usepackage{pgfplots}
\pgfplotsset{compat=1.18}
\usepgfplotslibrary{groupplots}
\usetikzlibrary{arrows.meta}
\usepackage{booktabs}
\usepackage[font=small,labelfont=bf,labelsep=period]{caption}
\usepackage[colorlinks,urlcolor=blue,linkcolor=blue,citecolor=blue]{hyperref}

\newcommand{\chapteri}[1]{#1}
\title{Phase-Aware Risk-Constrained Rendering\\for Eye-Tracked Autostereoscopic Displays}
\author{Takafumi Koike\\{\small Hosei University; RealImage Inc.}
  \and Kyosuke Yanagida\\{\small Hosei University}}
\date{}
\hypersetup{
  pdftitle={Phase-Aware Risk-Constrained Rendering for Eye-Tracked Autostereoscopic Displays},
  pdfauthor={Takafumi Koike and Kyosuke Yanagida}
}

\begin{document}
\twocolumn[{%
  \begin{@twocolumnfalse}
    \maketitle
    \begin{center}
      \begin{minipage}{0.90\textwidth}
        \small\itshape
        This work has been submitted to the IEEE for possible publication.
        Copyright may be transferred without notice, after which this version
        may no longer be accessible.
      \end{minipage}
    \end{center}
\begin{abstract}
Eye-tracked autostereoscopic displays must maintain stereo separation despite uncertain eye positions at photon time. We separate predicted optical phase from residual uncertainty and evaluate joint geometric crosstalk and intended-signal failure using finite-subpixel visibility. In central $8\times8$-pixel models of two similar parallax-barrier displays, we compare absolute predicted visibility and expected dominance with matched hard, power, and ramp attenuation under a common conservative Gaussian risk budget. With a 5\% crosstalk limit, 5\% failure budget, and 0.50 signal floor, saturating ramp attenuation of absolute visibility increases the minimum across sampled phases of the maximum feasible residual standard deviation by approximately 0.8 mm compared with hard attenuation, and reduces the range of those maxima by approximately 0.6 mm in both designs. The risk evaluation supports candidate design and selection. Fixed-success-interval linear programming provides a complementary drive-design benchmark.
\end{abstract}
  \end{@twocolumnfalse}
}]
\thispagestyle{plain}

\chapteri{E}ye-tracked autostereoscopic displays deliver separate images to the two eyes without glasses. In parallax-barrier displays, the light reaching each eye varies with the alignment of the eye, emitting subpixels, and periodic barrier apertures. Eye-position-dependent rendering controls this separation \cite{hori2024twoview,yanagida2026visiblearea}. Tracking, prediction, frame submission, and display response can leave position errors when the rendered light reaches the viewer. Even for the same residual distribution, the optical consequences depend on the predicted position relative to the barrier pattern.

Our research question is: \emph{How should an autostereoscopic display render stereo views when the viewer's eye position at photon time is uncertain?} We distinguish the predicted position, which sets the optical phase, from the residual uncertainty. We evaluate both stereo separation and the availability of intended light, and use the resulting probability of joint failure to compare and design rendering actions.

Our contributions are: (1) an observer-wise joint optical risk formulation that separates predicted optical phase and residual uncertainty at photon time; (2) quantitative phase-dependent feasibility assessment using finite-subpixel visibility and cumulative distribution function (CDF) integration; and (3) a comparison separating attenuation scores from attenuation functions, showing how saturating ramp attenuation of absolute predicted visibility, compared with its hard-threshold family, extends sampled residual tolerance and reduces its phase variation at the nominal requirements. We compare two similar parallax-barrier designs and use a fixed-success-interval linear program (LP) as a direct-drive benchmark. The findings are conditional on the modeled local geometry, numerical grids, and engineering requirements.

\section{Related Work}

\textbf{Eye-conditioned rendering and suppression.}
Perlin \emph{et al.} demonstrated a tracked autostereoscopic display using spatial and temporal multiplexing \cite{perlin2000autostereo}. Dynallax dynamically adjusts barrier parameters to steer viewing zones \cite{peterka2008dynallax}. For fixed optics, Hori \emph{et al.} selectively blacken subpixels to reduce crosstalk \cite{hori2024twoview}; Wu \emph{et al.} use ray-based per-pixel predistortion \cite{wu2025predistortion}. Our prior visible-area renderer mixes input views using projected finite-subpixel overlap with barrier apertures \cite{yanagida2026visiblearea}. Our related accepted work extends visible-area-based rendering to rotational misalignment and accelerates area calculation using a cumulative area function \cite{yanagidaMTAaccepted}. The present study builds on this geometric basis but addresses a different problem: risk-constrained rendering under photon-time residual uncertainty, rather than misalignment correction or acceleration of the area calculation. Lee \emph{et al.} applied position-dependent directional-subpixel weighting to reduce pixel crosstalk, together with measured offset-crosstalk compensation, and examined sensitivity to eye-tracking errors \cite{lee2020crosstalk}. These are precedents for eye-conditioned assignment and graded attenuation. Lee and Kang study display margin and use motion compensation to predict future eye positions \cite{lee2025motion}. Their display-margin concept is related to our state-wise success intervals; we additionally evaluate the probability mass of these intervals and the maximum feasible sampled residual standard deviation across optical phases. A lenticular-display patent describes adapting cell-selection thresholds using per-eye position probability clouds \cite{strandborg2025patent}. Rather than adjusting local visibility thresholds alone, we evaluate a joint observer-wise risk with a signal floor and compare attenuation functions at common requirements. In another optical architecture, confidence-driven view-volume control in layered optical see-through displays likewise links tracking uncertainty to display behavior \cite{ebner2024confidence}. Our earlier visible-area rendering provides the geometric transfer and view-mixing basis; the present study adds a photon-time residual law, observer-wise joint risk, phase-resolved feasibility and matched score/function comparisons.

\textbf{Optical transfer and display optimization.}
Woods reviews stereoscopic crosstalk mechanisms and measurement \cite{woods2012review}. Weissman and Woods distinguish unwanted light relative to intended light at the same observer \cite{weissman2011crosstalk}; IEC~62629-22-1 specifies optical measurements for autostereoscopic displays \cite{iec62629optical}. Li and Cao examine subjective and objective aspects of crosstalk \cite{li2025crosstalk}. We use a geometric analogue of the observed ratio together with a state-wise signal requirement. Computational displays have long optimized optical transfer, including light-field factorization \cite{wetzstein2012tensor} and linear-programming-based crosstalk cancellation in passive stereoscopic LCDs \cite{passive2013lp}. The latter targets contrast loss and signal feasibility in a different optical architecture; our benchmark instead imposes observer-specific ratio and signal constraints over an eye-position interval.

\textbf{Probabilistic constraints.}
Chance-constrained programming \cite{charnes1959chance}, convex approximations \cite{nemirovski2006chance} and the scenario approach \cite{calafiore2006scenario} are established optimization methods. We exploit the structure of a one-dimensional optical model to integrate success intervals and construct fixed-interval drive-design problems. The contribution is their display-specific formulation and phase-resolved evaluation, rather than new general-purpose probability integration or linear programming (LP).

\section{Optical Phase and Visible Area}

The emitting plane is $z=0$, the barrier plane is $z=g$, and both eyes are at distance $D>g$ from the emitting plane. Let $p$ be the pixel pitch, $W,H$ the panel dimensions in pixels, and $c\in\{0,1,2\}$ the RGB subpixel index. The modeled emitting rectangles have width $p/3$, height $p$, and centers
\begin{equation}
\begin{aligned}
x_i&=p[i_x-W/2+(c+1/2)/3],\\
y_i&=p(i_y-H/2).
\end{aligned}
\label{eq:phase_centers}
\end{equation}
We use the central eight pixel indices along each axis, with eye height zero. The emitting fill factor is one; the barrier aperture fraction is $\alpha$.

For an eye at horizontal coordinate $x_e$, the projected subpixel polygon has scale $m=1-g/D$ and center $m(x_i,y_i)+(g/D)(x_e,0)$. For slit-normal angle $\theta$ and normal $\mathbf n=(\cos\theta,\sin\theta)$, let $p_n=p_x\cos\theta$, where $p_x$ is the horizontal barrier pitch. With additive barrier offset $\phi_b$ (in millimeters along the slit normal, positive in the wrapped coordinate; distinct from the optical phase set by $\mu$), the open aperture mask is
\begin{equation}
M(\mathbf x_b)=\mathbf 1\!\left[
 |\operatorname{wrap}_{p_n}(\mathbf n^\top\mathbf x_b+\phi_b)|
 \le \alpha p_n/2\right],
\label{eq:phase_mask}
\end{equation}
where $\operatorname{wrap}_{p_n}$ maps into the centered period. The visible area $A_i(x_e)$ is the projected rectangle's overlap with the open apertures \cite{yanagida2026visiblearea}; the unobstructed projected area is $A_0=m^2p^2/3$.

\textbf{Normalized visibility.}
Let $a=mp\cos\theta/6$ and $b=mp\sin\theta/2$ for the positive angle in these designs. The normal offset of a uniformly sampled projected emitter is the sum of independent uniform offsets on $[-a,a]$ and $[-b,b]$. Its density is
\begin{equation}
\rho_n(v)=\begin{cases}
1/(2\max(a,b)),& |v|\le |a-b|,\\
(a+b-|v|)/(4ab),& |a-b|<|v|<a+b,\\
0,&\text{otherwise}.
\end{cases}
\end{equation}
Writing $c_i(x_e)=m\mathbf n^\top(x_i,y_i)+(g/D)\cos\theta\,x_e+\phi_b$, normalized visibility is
\begin{equation}
A_i(x_e)/A_0=\int_{\mathbb R}\rho_n(v)\mathbf 1[
|\operatorname{wrap}_{p_n}(v+c_i(x_e))|\le \alpha p_n/2]\,dv .
\end{equation}
The normal density is trapezoidal (triangular if $a=b$); its integral over the aperture is generally piecewise quadratic, not a trapezoidal visibility function. Linear interpolation of sampled areas supplies the numerical model used for the main comparisons.

For the same projected rectangle and aperture geometry, this normal-density integral evaluates the same overlap area as the cumulative-area formulation in our related work \cite{yanagidaMTAaccepted} (Eq.~(12) for a single target aperture and nonzero normal components). Unlike that work's black-matrix-aware emitting rectangles and rotational-misalignment model, we use full-fill rectangles, a fixed barrier orientation and an explicitly periodic aperture mask.

\textbf{Exact equivalence and periodicity.}
For the tested designs, $\tan\theta=1/6$. The projected normal coordinate before the eye displacement and phase is
\begin{equation}
\begin{aligned}
k_i&=6(i_x-W/2)+(i_y-H/2)+2c+1,\\
\xi_i&=m p\cos\theta\, k_i/6 .
\end{aligned}
\label{eq:phase_class}
\end{equation}
Equal integer $k_i$ means identical normal coordinates and identical projected rectangle shape, hence identical geometric visibility functions. We compute these coordinates from the integer classes rather than separate floating-point dot products, and use a common analytic rectangle-overlap formula. This prevents a hard score threshold from arbitrarily separating mathematically equal scores. It is a numerical convention for candidate generation, not a physical restriction that equal-class subpixels must have equal drives.

The horizontal eye displacement enters through $(g/D)\cos\theta\,x_e$. Therefore the exact period of each fixed subpixel's direct geometric visibility is
\begin{equation}
T=\frac{p_n}{(g/D)\cos\theta}
  =\frac{p_xD}{g}.
\label{eq:phase_period}
\end{equation}
Near the ideal pitch, the normal-coordinate spacing yields 16 approximately repeating phase classes, with 12 subpixels per nominal residue class in the tile. A shift by $T/16$ approximately permutes columns of the visibility array. The actual pitches deviate from ideal pitch, so these residues are not exact equal-normal-coordinate classes and the short shift is not an exact optical period. We evaluate the full $T$.

\section{Phase-Aware Risk-Constrained Rendering}

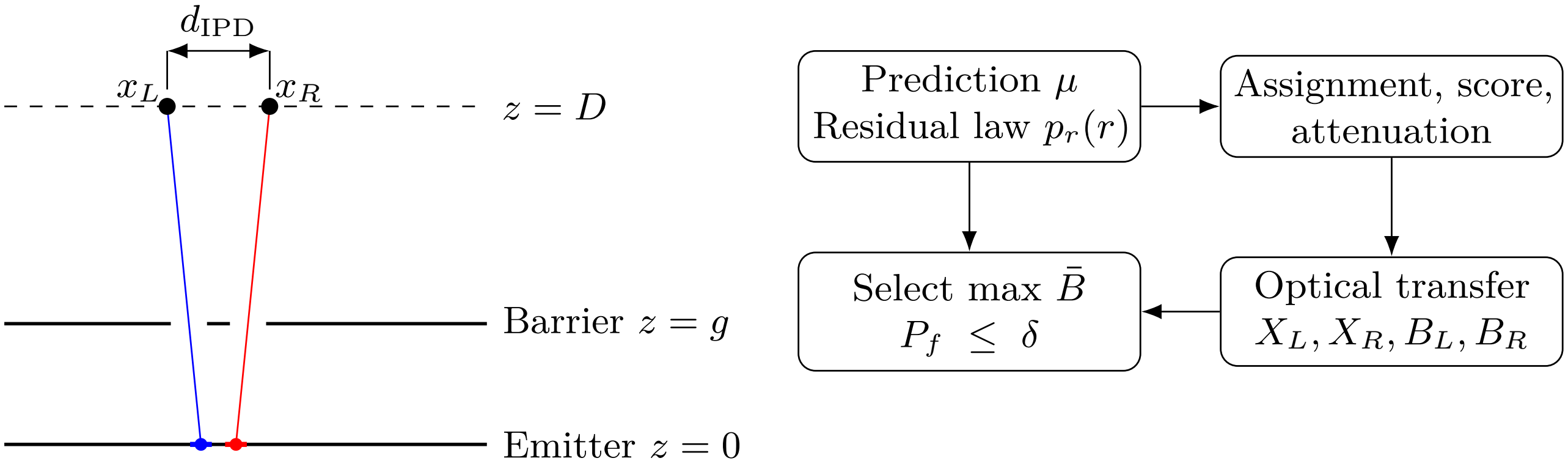
\begin{figure*}[!t]
\centering
\resizebox{0.94\textwidth}{!}{\begin{tikzpicture}[font=\small,>=Latex]
\coordinate (emitL) at (1.63,0);
\coordinate (emitR) at (1.92,0);
\coordinate (eyeL) at (1.35,2.8);
\coordinate (eyeR) at (2.2,2.8);
\draw[thick] (0,0)--(4,0) node[right]{Emitter $z=0$};
\draw[thick] (0,1)--(1.38,1) (1.68,1)--(1.87,1) (2.17,1)--(4,1) node[right]{Barrier $z=g$};
\draw[dashed] (0,2.8)--(4,2.8) node[right]{$z=D$};
\draw[blue,very thick] (1.54,0)--(1.72,0);
\draw[red,very thick] (1.83,0)--(2.01,0);
\draw[blue] (emitL)--(eyeL);
\draw[red] (emitR)--(eyeR);
\fill[blue] (emitL) circle(1.5pt);
\fill[red] (emitR) circle(1.5pt);
\fill (eyeL) circle(2pt) node[above left,inner sep=1pt]{$x_L$};
\fill (eyeR) circle(2pt) node[above right,inner sep=1pt]{$x_R$};
\draw[thin] (1.35,2.94)--(1.35,3.26) (2.2,2.94)--(2.2,3.26);
\draw[<->] (1.35,3.26)--(2.2,3.26) node[midway,above]{$d_{\rm IPD}$};
\node[draw,rounded corners,align=center,text width=2.6cm] (p) at (8.0,2.8) {Prediction $\mu$\\Residual law $p_r(r)$};
\node[draw,rounded corners,align=center,text width=2.6cm] (a) at (11.5,2.8) {Assignment, score,\\attenuation};
\node[draw,rounded corners,align=center,text width=2.6cm] (o) at (11.5,1.1) {Optical transfer\\$X_L,X_R,B_L,B_R$};
\node[draw,rounded corners,align=center,text width=2.6cm] (c) at (8.0,1.1) {Select max $\bar B$\\$P_f\le\delta$};
\draw[->] (p)--(a); \draw[->] (a)--(o); \draw[->] (o)--(c); \draw[->] (p)--(c);
\end{tikzpicture}}
\caption{Optical layout and phase-aware design (schematic, not to scale). Colored lines indicate illustrative optical paths from emitting subpixels to the eye positions, rather than visual axes. The prediction sets optical phase; the residual law sets risk weights. Assignment, score and attenuation function generate drives; optical transfer and joint risk determine selection.}
\label{fig:phase_framework}
\end{figure*}

\textbf{Photon-time state.}
Let $t_s$ denote the tracking time and $t_p$ photon time. We condition rendering on a predicted binocular state and the distribution of its residual given information $\mathcal H_{t_s}$. In the implemented horizontal model, $\mu$ is the predicted eye midpoint at $t_p$, $r$ its residual, and $d_{\rm IPD}$ the fixed design IPD:
\begin{equation}
 x_L=\mu+r-d_{\rm IPD}/2,\quad x_R=\mu+r+d_{\rm IPD}/2 .
\label{eq:phase_eyes}
\end{equation}
The optical phase depends on $\mu$ and the residual distribution specifies the uncertainty around it. Figure~\ref{fig:phase_framework} summarizes the design problem.

\textbf{Observer-wise transfer.}
For fixed linear drive coefficients $d_{i,L},d_{i,R}\ge0$ with $d_{i,L}+d_{i,R}\le1$, subpixel intensity is $d_{i,L}I_{i,L}+d_{i,R}I_{i,R}$. Let $e\in\{L,R\}$ index the eyes, $\mathbf A_e$ be the vector of areas at $x_e$, and $\bar e$ the opposite view. Define
\begin{equation}
\begin{aligned}
U_e&=\textstyle\sum_i A_i(x_e),\\
J_e&=\mathbf d_e^\top\mathbf A_e,\quad
G_e=\mathbf d_{\bar e}^\top\mathbf A_e,\\
B_e&=J_e/(U_e+\epsilon),\quad X_e=G_e/J_e,\\
B&=\min(B_L,B_R),\quad X=\max(X_L,X_R).
\end{aligned}
\label{eq:phase_signals}
\end{equation}
Here $\epsilon=10^{-12}$ in area units; $X_e$ is evaluated for valid states only. The ratio compares leakage to intended signal at the same observer. A state succeeds if the optical geometry is valid, both eye reference areas are positive, both normalized intended signals $B_e$ exceed $10^{-9}$, $X\le X_{\rm tol}$, and $B\ge b_{\rm floor}$. The validity checks handle undefined ratios; the positive signal floor already excludes near-zero intended signals in the tested finite geometry. We use joint failure probability $P_f=1-\Pr(\text{success}\mid\mathcal H_{t_s})$ under the specified conditional residual law. In contrast to normalized leakage alone, uniform positive dimming cannot reduce joint failure: it preserves the valid ratios, reduces $B$, and may create additional invalid states.

\textbf{Probability and objective.}
For $r\sim\mathcal N(0,\sigma^2)$, let $\Omega=[-4\sigma,4\sigma]$ and $Z=\Phi(4)-\Phi(-4)$. With a fixed action and linearly interpolated area lookup, success is tested using the affine inequalities
\begin{equation}
\begin{aligned}
 G_e-X_{\rm tol}J_e&\le0,\\
 b_{\rm floor}(U_e+\epsilon)-J_e&\le0
\end{aligned}
\label{eq:phase_affine}
\end{equation}
and the positive-reference and near-zero checks. Splitting $\Omega$ at the union of both eyes' shifted lookup knots gives affine tests on each cell. Their intersections give success intervals $[r_j^-,r_j^+]$ after merging neighboring components. For reference, the conditional risk and the conservative risk used for all reported comparisons are, respectively,
\begin{equation}
\begin{aligned}
S&=\sum_j[\Phi(r_j^+/\sigma)-\Phi(r_j^-/\sigma)],\\
P_{\rm tr}&=1-S/Z,\qquad P_{\rm out}=1-S .
\end{aligned}
\label{eq:phase_cdf}
\end{equation}
$P_{\rm out}$ counts all omitted tail mass as failure and bounds the full-Gaussian risk from above; the omitted mass is approximately $6.33\times10^{-5}$. The signal objective is $\bar B=\mathbb E[B\mid r\in\Omega]$ in both conventions. Thus probability integration is exact within the piecewise-affine model (up to numerical arithmetic), not within physical optics. Mean-signal quadrature includes both successful and failed states in the support. A single asymmetric success interval is evaluated by its two endpoints, while a general success set can have multiple components.

For a finite candidate set $\mathcal A(\mu,\sigma)$, the design selects a nonblack action maximizing $\bar B$ subject to $P_f\le\delta$. If the set has no feasible action, a minimum-risk drive may be reported as an infeasible reference. This is constrained optimization over the specified set.

\begin{figure*}[!t]
\centering
\resizebox{0.9\textwidth}{!}{\begin{tikzpicture}[font=\small]
\node[draw,rounded corners,text width=4.4cm,align=center] (p) at (0,2.7) {Absolute point visibility\\$q^A=(A^L(0)+A^R(0))/A_0$};
\node[draw,rounded corners,text width=4.4cm,align=center] (e) at (0,1.1) {Expected dominance\\$q^E=|\bar A^L-\bar A^R|/(\bar A^L+\bar A^R)$};
\begin{axis}[at={(4.4cm,0)},anchor=south west,width=6.5cm,height=4.2cm,xmin=0,xmax=1,ymin=0,ymax=1.06,xlabel={Score $q$},ylabel={Drive scale $s$},legend style={font=\scriptsize,at={(.03,.97)},anchor=north west},grid=major]
\addplot[black,dashed,thick] coordinates {(0,0)(.5,0)(.5,1)(1,1)};\addlegendentry{Hard}
\addplot[blue,thick,domain=0:1,samples=51]{x^4};\addlegendentry{Power}
\addplot[teal,thick] coordinates {(0,0)(.3,0)(.7,1)(1,1)};\addlegendentry{Ramp}
\end{axis}
\end{tikzpicture}}
\caption{Score and attenuation are separate choices. Left: the absolute point score and expected dominance use different optical information. Right: illustrative hard, power and ramp functions, not selected parameters or performance results.}
\label{fig:r4_scores}
\end{figure*}
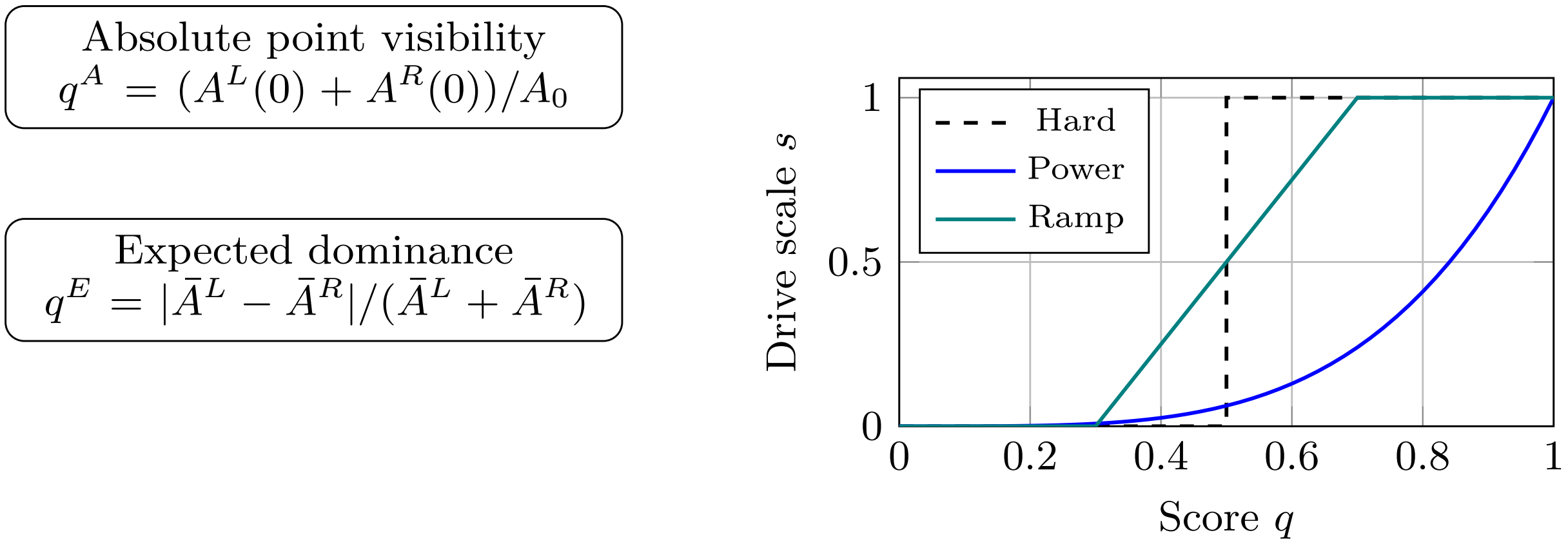

\textbf{Assignment, score and attenuation.}
Write $d_{i,e}=f_{i,e}s(q_i;\eta)$, with nonnegative assignment fractions and attenuation $s\in[0,1]$. Let $A_i^e(r)=A_i(x_e)$ at the eye coordinate of Eq.~\eqref{eq:phase_eyes}; the argument zero denotes the predicted position, not the coordinate origin. Point assignment uses $f_{i,e}=A_i^e(0)/(A_i^L(0)+A_i^R(0))$ when the denominator exceeds $10^{-12}$ mm$^2$ and zero otherwise. Our primary comparison fixes this assignment and uses two scores:
\begin{equation}
\begin{aligned}
q_i^A&=(A_i^L(0)+A_i^R(0))/A_0,\\
q_i^E&=|\bar A_i^L-\bar A_i^R|/(\bar A_i^L+\bar A_i^R),\\
\bar A_i^e&=\mathbb E[A_i^e(r)] .
\end{aligned}
\end{equation}
The expected score is zero at near-zero total area. It is the dominance of expected areas, not the expectation of dominance. For these designs the absolute score lies in $[0,1]$ because the two eyes have disjoint positive visibility supports. Three functions are applied to each score:
\begin{equation}
\begin{aligned}
s_H(q;t)&=\mathbf1[q\ge t],\\
s_P(q;\beta)&=q^\beta,\\
s_R(q;l,u)&=\min(1,\max(0,(q-l)/(u-l))).
\end{aligned}
\end{equation}
Power at $\beta=0$ gives no attenuation ($s\equiv1$); ramp requires $l<u$. The six families A-hard, A-power, A-ramp, E-hard, E-power and E-ramp all include unsuppressed Point. The primary ramp family does not additionally union all hard masks. Absolute-score candidate generation at fixed $\mu$ is independent of $\sigma$. The reported adaptive selection uses the residual law for every family; risk evaluation can also be used to assess fixed parameter choices offline. Figure~\ref{fig:r4_scores} illustrates the distinction.

The fixed luminance rule of our related work \cite{yanagidaMTAaccepted} (Eq.~(6)) corresponds to A-power with $\beta=1$ in the negligible-regularization limit when the two eyes have disjoint positive visibility supports and use the same normalized areas. The earlier rule uses absolute area difference and an additive denominator regularizer, whereas A-power uses the area sum and Point assignment with a near-zero area cutoff; the rules are not generally equivalent. Here we evaluate attenuation functions and their selection under a common joint risk requirement, not the fixed rule as a new contribution.

For reference, Mixed denotes the union of E-hard and E-power with point assignment. Expected also uses expected-area assignment. Guard retains point assignment and uses the minimum signed dominance over a symmetric interval $[-h_G,h_G]$, clipped to $[0,1]$ and set to zero for inactive assignment or any zero-total-area state. These are ancillary comparisons, not distinct levels of a fully controlled factorial experiment. Matching the function grids across scores isolates a specific contrast; different function types have different parameter counts and candidate sets.

\textbf{Fixed-success-interval LP.}
For a chosen interval $[r_-,r_+]\subset\Omega$ with conditional mass at least $1-\delta$ (or unconditional mass at least $1-\delta$ for conservative risk), impose Eq.~\eqref{eq:phase_affine} for both eyes at every lookup knot inside the interval and its endpoints. Affinity ensures the constraints hold throughout each interpolated segment. The drive capacity constraints hold everywhere. At quadrature states $r_j$ with normalized weights $w_j$, introduce $t_j\le B_L(r_j)$ and $t_j\le B_R(r_j)$. The LP is
\begin{equation}
\begin{aligned}
\max_{\mathbf d_L,\mathbf d_R,\mathbf t}\;&
 \sum_j w_j t_j\\
\text{s.t. }& d_{i,L},d_{i,R}\ge0,\ d_{i,L}+d_{i,R}\le1,\\
& t_j\le B_e(r_j)\quad(e=L,R),\\
&\text{Eq.~\eqref{eq:phase_affine} at interval knots}.
\end{aligned}
\label{eq:phase_lp}
\end{equation}
Optical areas and denominators are fixed coefficients. The floor excludes near-zero signals and we check positive reference areas. The LP maximizes the discretized mean minimum signal for that interval. Different interval placements or disconnected success sets remain possible in the original probability-constrained design.

\section{Evaluation}

\begin{table}[!t]
\centering\small
\caption{Approximate characteristics of the two modeled display designs. Values describe the designs at a coarse scale; simulations use the original fixed, unrounded design profiles. Both use $\alpha=0.25$, $\tan\theta=1/6$, rectangular full-fill emitters and a central $8\times8$ RGB tile. The 3D-iPad phase offset is assumed, not measured. Detailed proprietary design parameters are withheld.}
\label{tab:phase_geometry}
\begin{tabular}{@{}lrr@{}}\toprule
Parameter & 3D-32 & 3D-iPad\\\midrule
Panel format & Approx. 4K & Approx. $2.7$K $\times$ $2$K\\
Pixel pitch $p$ (mm) & $\approx0.2$ & $\approx0.1$\\
Barrier pitch $p_x$ (mm) & $\approx0.5$ & $\approx0.3$\\
Gap $g$ (mm) & $\approx4$ & $\approx0.8$\\
Distance $D$ (m) & $\approx0.9$ & $\approx0.4$\\
Design IPD (mm) & 60--65 & 60--65\\
\bottomrule
\end{tabular}
\end{table}

Table~\ref{tab:phase_geometry} gives approximate descriptive characteristics of two similar barrier implementations, not a self-consistent numerical input profile. The design IPD is derived from the original device profile using $p_x(D+g)/(2g)$, distinct from the model half-period $T/2$ by $p_x/2$. No physical distance-reference correction is inferred. The geometry uses straight propagation. The exact design parameters and device-specific phase reference are retained in the internal simulation record. All results use those original parameters, not the rounded values in Table~\ref{tab:phase_geometry}.

Preliminary eye-tracking measurements involving human participants were conducted with participant consent. These preliminary measurements were not reviewed by an institutional ethics committee. The numerical results reported in this article do not directly use these measurements.

The results reported in this article are based on geometric optical simulations using fixed display-design profiles and assumed horizontal eye-position residual distributions. The residual standard deviations and joint risk requirements are engineering evaluation conditions, rather than estimates fitted to measurements from human participants.

We use $X_{\rm tol}=0.05$, $\delta=0.05$, and $b_{\rm floor}=0.50$ as engineering requirements. The 192-subpixel tile is evaluated using absolute single-eye positions from $-180$ to $180$ mm in a 0.25-mm interpolated lookup. Expected references use 25-point Gauss--Hermite integration over the full Gaussian. Mean signal uses 3,200 normalized Gaussian-weighted midpoints over $\Omega$. Risk uses CDF crossings. The reported comparisons use conservative outside-support failure risk. Ties favor lower risk and then fixed drive order; black is excluded.

For both scores, hard thresholds enumerate all distinct nonblack masks of that score (zero and the next representable value above each distinct score). This is exhaustive within the score-threshold family with equal scores assigned equal attenuation, not over arbitrary binary assignments within an exact class. Power enumerates $\beta=0$--64 in steps of 0.025. Ramp enumerates $0\le l<u\le1$ on a 0.025 grid for the primary comparison, with a coarser 0.05 grid for separate numerical-resolution checks. All sets include Point. Candidate counts report distinct nonblack drives grouped to 12 decimal places; exact equality is used for optimization deduplication. Guard widths are $h_G/\sigma=0,0.5,1,1.5,1.96,2,3$.

The full phase grids are 512 (3D-32) and 504 (3D-iPad) uniform samples in $[-T/2,T/2)$. For each phase we evaluate $\sigma=10.5,10.7,10.9$ mm, and locate the largest feasible sampled $\sigma^*$ using the basic grid 9.5--11.2 mm in steps of 0.1 mm plus 8, 9 and 12 mm; transition intervals are refined to 0.025 mm for the fine ramp grid (0.05 mm for the coarse grid). No monotonicity assumption is made. The maximum is over sampled values, not a continuous boundary. The explored 8--12-mm residual standard deviations probe the feasibility boundary rather than characterize measured tracking errors. For example, uncompensated latency of 50 ms at a constant lateral speed of 200 mm/s would cause a 10-mm displacement; this systematic error is not the standard deviation of a residual after prediction.

For requirement sensitivity, we compare A-hard and A-ramp over the same full 512/504 phases at five requirements: nominal, signal floors 0.45 and 0.55, and crosstalk limits 0.04 and 0.06 (one change at a time). We retain $\delta=0.05$, the conservative Gaussian risk, 0.25-mm lookup and 0.025 ramp grid. We scan all 161 residual standard deviations from 8 to 12 mm in steps of 0.025 mm without assuming monotonicity. The nominal A-hard and A-ramp maxima agree with the primary search. We also evaluate a fixed A-ramp $(l,u)=(0,0.30)$, chosen retrospectively after inspecting full-phase results, using this same scan at nominal requirements. Only attenuation parameters are fixed: Point assignment and absolute visibility vary with predicted position. We compare its mean signal with adaptive selection at $\sigma=10.5,10.7$ mm on all phases.

Separate numerical checks use eight representative phases ($\mu=jT/128$, $j=0,\ldots,7$), not the full-period grid; the representative requirement sweep uses a 0.05 ramp grid and 0.025-mm residual refinement. We compare finer ramp grids, phase grids shifted in the positive direction by $T/1024$ (3D-32) and $T/2016$ (3D-iPad), and representative lookup and direct area evaluations.

For the LP benchmark we retain conservative central symmetric success-interval solutions at $\mu=0,T/32$, $\sigma=10.9$ mm. We retain this high-residual benchmark from the earlier candidate comparison, in which Mixed is infeasible at all four device--phase settings. It probes drive-design trade-offs near the sampled feasibility boundary; it is not derived from measured residuals or physical limits and does not establish performance over all residual levels or phases. The retained LP solutions use the same lookup, interval constraints, engineering requirements and 3,200-point objective. We separately evaluate selected fixed drives using direct geometric CDF integration. We use the central interval as the benchmark throughout.

\section{Results}

\textbf{Maximum sampled residual tolerance.}
Table~\ref{tab:r4_star} summarizes the full-period sampled $\sigma^*$ distributions. Changing A-hard to A-ramp increases the minimum over evaluated phases from 10.150 to 10.925 mm in 3D-32 and from 10.025 to 10.825 mm in 3D-iPad. The phase ranges decrease from 0.675 to 0.075 mm and from 0.700 to 0.100 mm, respectively. At the nominal requirements this corresponds to an increase of approximately 0.8 mm in the minimum across sampled phases and a reduction of approximately 0.6 mm in the range of $\sigma^*$ in both models. The increase compares two minima, which need not occur at the same phase. For the same-phase differences (Ramp minus Hard), the minimum is 0.175/0.175 mm, median 0.2875/0.3000 mm, mean 0.3944/0.3971 mm and maximum 0.850/0.900 mm (3D-32/3D-iPad). With the expected-dominance score, changing E-hard to E-ramp increases the minimum from 10.175 to 10.875 mm and from 9.975 to 10.750 mm, respectively, at the same requirements; the corresponding ranges change from 0.675 to 0.150 mm and from 0.750 to 0.150 mm. The same-phase mean gains are 0.3387/0.3608 mm. At nominal requirements both scores show strictly higher sampled tolerance with ramp than hard at every evaluated phase (512/504 per score). The primary sample sequences exhibit no reentry after failure, but the finite grids do not imply general monotonicity or continuous-phase feasibility.

\begin{table*}[!t]
\centering\small
\caption{Maximum feasible sampled residual standard deviation $\sigma^*$ (mm): minimum, median, maximum and range over 512/504 uniform phases. Conservative risk, 0.025 ramp grid, 0.25-mm lookup. Median rounded to three decimals; numerical sampling precision is not physical accuracy.}
\label{tab:r4_star}
\begin{tabular}{@{}lrrrrrrrr@{}}\toprule
&\multicolumn{4}{c}{3D-32}&\multicolumn{4}{c}{3D-iPad}\\
Family&Min.&Median&Max.&Range&Min.&Median&Max.&Range\\\midrule
A-hard & 10.150 & 10.638 & 10.825 & 0.675 & 10.025 & 10.550 & 10.725 & 0.700\\
A-power & 10.400 & 10.425 & 10.600 & 0.200 & 10.275 & 10.300 & 10.500 & 0.225\\
A-ramp & 10.925 & 10.975 & 11.000 & 0.075 & 10.825 & 10.875 & 10.925 & 0.100\\
E-hard & 10.175 & 10.675 & 10.850 & 0.675 & 9.975 & 10.550 & 10.725 & 0.750\\
E-power & 10.750 & 10.800 & 10.925 & 0.175 & 10.650 & 10.700 & 10.825 & 0.175\\
E-ramp & 10.875 & 10.950 & 11.025 & 0.150 & 10.750 & 10.850 & 10.900 & 0.150\\
\bottomrule
\end{tabular}

\end{table*}

\begin{figure*}[!t]
\centering
\includegraphics[width=375pt]{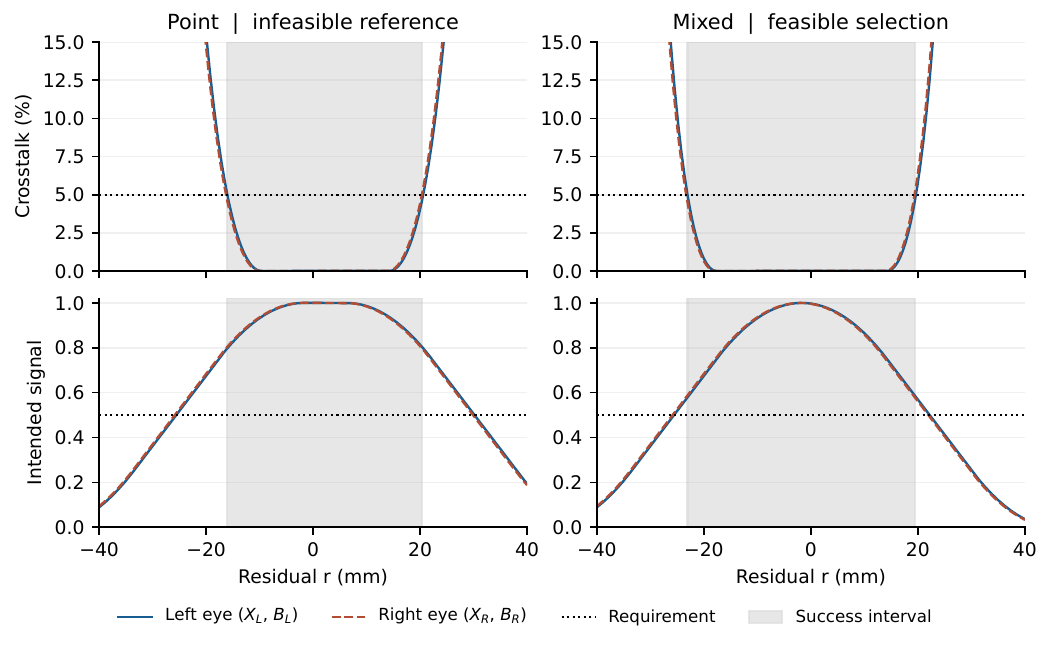}\\[2pt]
\includegraphics[width=393pt]{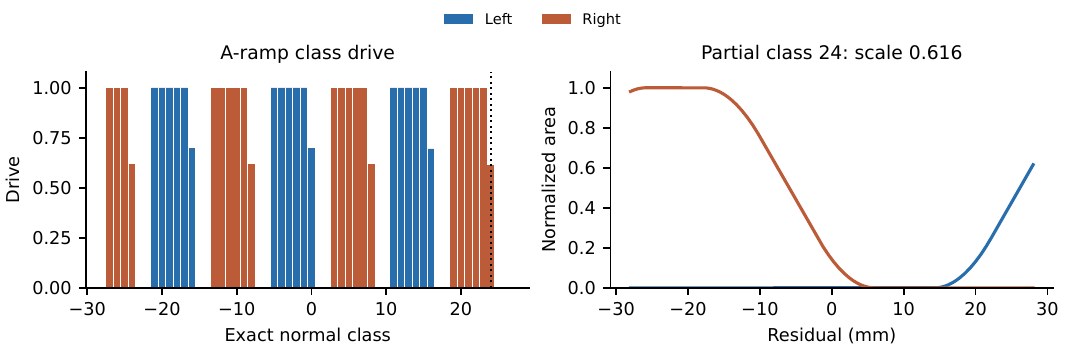}
\caption{Top: saved 3D-32 Point and Mixed state curves at $\mu=0$, $\sigma=10$ mm under conservative risk; Point is infeasible, Mixed feasible. Shaded intervals satisfy both eyes' ratio and signal requirements; ratios above 15\% are outside the displayed range. Bottom: selected A-ramp at $\mu=0$, $\sigma=10.9$ mm, showing class drive and direct normalized visibility of a partially driven class. The panels show two distinct residual conditions.}
\label{fig:r4_states}
\end{figure*}

\begin{figure*}[!t]
\centering
\includegraphics[width=429pt]{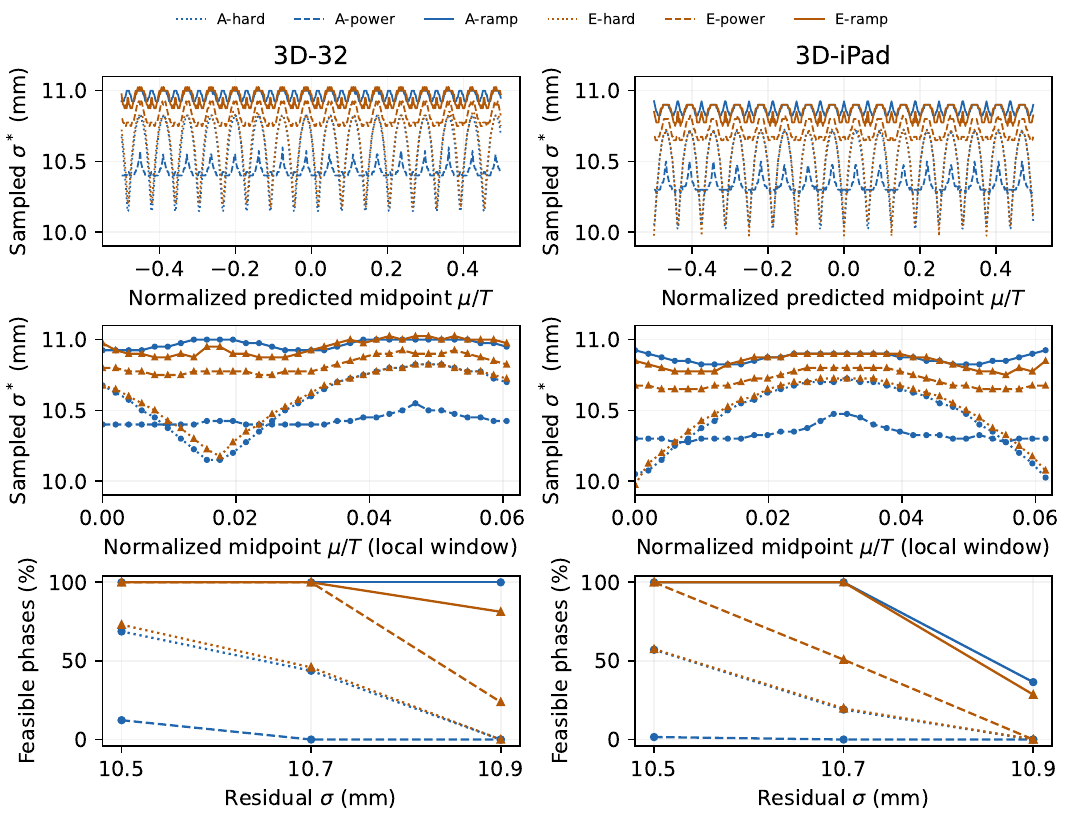}
\caption{Sampled $\sigma^*$ versus normalized predicted midpoint $\mu/T$ over the full period (top), a local window from $0$ to $1/16$ without folding (middle), and feasible fractions at the three tested residual standard deviations (bottom). Curves connect finite samples only. Conservative risk; 0.025 ramp grid.}
\label{fig:r4_phase}
\end{figure*}

Figure~\ref{fig:r4_phase} shows the sampled tolerance and feasibility over each full period. We evaluate the full optical period for each design on the specified uniform phase grids; $T/16$ is only a nominal short repeat. Folding gives 32 and 63 distinct nominal phases, with 32 and 31.5 grid intervals per short repeat, respectively. The iPad folded phases interleave across repeats; they are not independent observations or 63 local samples per repeat. The similar normalized tolerances describe two similar optical designs, not a universal scaling law.

\textbf{Separating scores from attenuation.}
With hard masks, at $\sigma=10.5$ mm the absolute score passes 352/512 and 288/504 samples; expected dominance passes 374/512 and 290/504, with near-zero mean-signal difference on common feasible phases. With power attenuation, absolute visibility passes 63/512 and 8/504 whereas expected dominance passes every phase, improving common-feasible mean signal by 0.0493 and 0.0402. At 10.7 mm, A-power is infeasible everywhere, whereas E-power passes 512 and 256 samples. These are matched-function comparisons, not proof of a general causal effect across arbitrary candidate spaces. A-power has lower median $\sigma^*$ than A-hard in both designs (Table~\ref{tab:r4_star}); graded drive alone is therefore not sufficient to infer improved tolerance.

Both ramp scores pass every sample at 10.5 and 10.7 mm. At 10.7 mm the paired mean-signal improvement E-ramp minus A-ramp is 0.00298/0.00222. At 10.9 mm A-ramp passes 512/512 and 184/504 samples; E-ramp passes 416/512 and 144/504. For 3D-32 the 416 common feasible phases favor E-ramp in mean by 0.00316, with 96 phases feasible only for A-ramp. For 3D-iPad the 128 common phases have mean difference $-0.00098$, with 56 A-only and 16 E-only phases. Compared with Mixed, A-ramp at 10.9 mm adds 390 and 184 feasible phases, respectively. Distribution-dependent scoring is not necessary for the observed expansion; adaptive selection in this comparison uses the residual law.

\textbf{Fixed ramp versus adaptive selection.}
The retrospectively chosen fixed ramp $(l,u)=(0,0.30)$ attains the same minimum sampled residual tolerance as adaptive A-ramp (10.925/10.825 mm), but adaptive selection raises phase-specific tolerance at 192/512 and 264/504 phases. Both are feasible at every sampled phase for $\sigma=10.5,10.7$ mm. Over the full phase grids, the paired mean intended-signal gains of adaptive minus fixed are 0.02888 and 0.02135 for 3D-32 and 0.02666 and 0.01718 for 3D-iPad, respectively. Thus matching the worst sampled tolerance does not imply matching phase-specific tolerance or intended signal.

\begin{figure*}[!t]
\centering
\includegraphics[width=425pt]{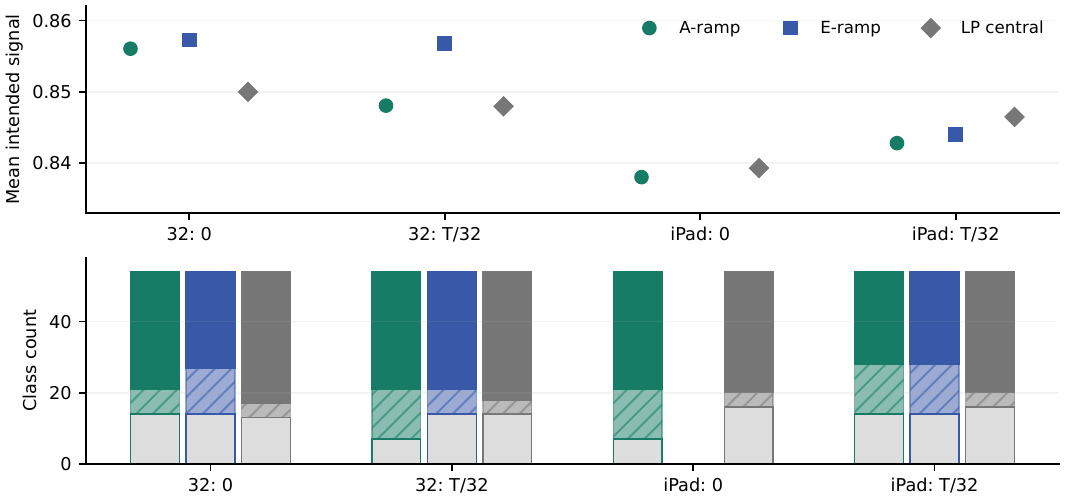}
\caption{Representative conditions at $\sigma=10.9$ mm: selected A/E-ramp and retained central symmetric LP objectives and class drive categories. Only feasible solutions under direct conservative CDF evaluation are plotted for the objective. Stacked bars indicate Dark (pale gray), Intermediate (hatched) and Full (solid) classes by mean total drive; thresholds are for display only. The benchmark optimizes the central interval.}
\label{fig:r4_lp}
\end{figure*}

\textbf{Ramp and direct-drive benchmark.}
At $\sigma=10.9$ mm, A-ramp is feasible in all four representative device--phase conditions (confirmed by direct optical CDF evaluation), even though Mixed fails. The central symmetric LP is also feasible. Figure~\ref{fig:r4_lp} compares mean signal and class structure. The best of the two ramps exceeds the retained central-interval LP objective by 0.00728 and 0.00881 in 3D-32, and falls short by 0.00127 and 0.00245 in 3D-iPad. The LP is optimized for its specified interval; these differences do not measure a gap to a global chance-constrained optimum.

For 3D-32 at $\mu=0$, the direct success interval of A-ramp is approximately $[-22.737,20.313]$ mm versus $[-21.364,21.364]$ mm for the central LP. Left and right crosstalk constraints are active at the respective A-ramp endpoints. At $\mu=T/32$ its right endpoint is instead limited by the left-eye signal floor. The LP endpoints are leakage-ratio limited in all four conditions. By contrast, for the infeasible A-hard reference at the iPad center ($\sigma=10.5$ mm), both success-interval endpoints are signal-floor limited. For visualization, we classify the 54 exact classes by mean total drive: Dark at most 0.001, Full at least 0.999, and Intermediate otherwise. A-ramp has 7, 14, 14 and 14 Intermediate classes in the four conditions, versus 4 each for the LP. At the iPad $\mu=T/32$, the A-ramp counts are 14 Dark, 14 Intermediate and 26 Full. These display thresholds do not change the drives, risk or objective. None mixes both source views. In the LP, individual drives may vary within a class. The representative successful drives have a single success component; multiple components are not excluded in general. Figure~\ref{fig:r4_states} illustrates state-wise constraints and a boundary class. A noncentral success interval may yield higher signal than a fixed central interval without violating fixed-interval LP optimality.

\textbf{Requirements and numerical resolution.}
Table~\ref{tab:requirements} reports the full-phase A-hard/A-ramp comparison using the 161-point residual scan. Across the five tested requirements the increase in the minimum $\sigma^*$ ranges from 0.525 to 1.225 mm, while the change in its phase range is between $-1.200$ and $+0.025$ mm. At floor 0.45 the range is unchanged for 3D-32 and increases by 0.025 mm for the iPad. No sampled phase loses tolerance in these comparisons, but 13 phases tie for 3D-32 at floor 0.55. The nominal A-hard/A-ramp results agree with Table~\ref{tab:r4_star}. These results do not establish universal improvement or optical-parameter sensitivity. In the separate eight-phase, coarse-ramp requirement sweep, iPad E-ramp exhibits a sampled reentry at $\mu=0$, floor 0.45 (first failure 11.225, last feasible sample 11.275 mm).

\begin{table*}[!t]
\centering\small
\caption{Requirement sensitivity at 512/504 phases and 161 residual samples. Increase in minimum $\sigma^*$ and Hard-to-Ramp phase ranges (mm) for the absolute score. Conservative risk, $\delta=0.05$, 0.25-mm lookup, 0.025 ramp grid.}
\label{tab:requirements}
\begin{tabular}{@{}ccrrrr@{}}\toprule
& & \multicolumn{2}{c}{3D-32} & \multicolumn{2}{c}{3D-iPad}\\
$X_{\rm tol}$ & $b_{\rm floor}$ & $\Delta\min\sigma^*$ & Phase range & $\Delta\min\sigma^*$ & Phase range\\\midrule
0.05 & 0.50 & 0.775 & 0.675 $\to$ 0.075 & 0.800 & 0.700 $\to$ 0.100 \\
0.05 & 0.45 & 0.525 & 0.275 $\to$ 0.275 & 0.525 & 0.250 $\to$ 0.275 \\
0.05 & 0.55 & 1.225 & 1.500 $\to$ 0.300 & 1.200 & 1.475 $\to$ 0.325 \\
0.04 & 0.50 & 0.650 & 0.450 $\to$ 0.125 & 0.650 & 0.475 $\to$ 0.150 \\
0.06 & 0.50 & 0.925 & 0.900 $\to$ 0.125 & 0.925 & 0.900 $\to$ 0.125 \\
\bottomrule
\end{tabular}

\end{table*}

At 10.9 mm, refining the ramp grid from 0.05 to 0.025 changes iPad A-ramp coverage from 48 to 184 of 504 and E-ramp from 80 to 144; 3D-32 A-ramp remains 512/512 and E-ramp changes 352 to 416. A shifted phase grid at 0.05 gives 40/504 and 88/504 for iPad A/E-ramp. At 10.7 mm both ramps retain full sampled coverage under these checks. The 10.9-mm fractions are grid-sensitive, not precise physical limits. Equal parameter steps need not yield equal effective resolution in drive space because the two scores have different distributions. Even the sampled range reduction at nominal requirements may change slightly with finer phase or parameter grids. Fixed-drive risk differences from direct geometry in representative checks are at most $1.83\times10^{-5}$ and $7.39\times10^{-7}$ for 0.25 and 0.05-mm lookup. Recomputing the candidate scores and reselecting change feasibility in one A-power condition; the four representative A-ramp results persist. Near a visibility-support boundary, small area changes can alter Point assignment or a Guard mask; equality of exact normal classes does not imply equality of scores for neighboring nominal classes. The principal full-period results remain lookup-based. The four central-interval LP solutions lie effectively on the risk boundary in the 0.25-mm lookup model: the two iPad conditions exceed the literal 0.25-mm lookup CDF budget by approximately $1.53\times10^{-16}$, while all four pass the stored solver's primal feasibility check and the 0.05-mm lookup CDF check. Direct-geometric risk margins $\delta-P_f$ range from $5.81\times10^{-6}$ to $1.73\times10^{-5}$. Although all four pass direct re-evaluation, these small margins make feasibility classification sensitive to optical discretization and numerical precision. Literal lookup risk, solver tolerance and direct CDF results are kept distinct.

\textbf{Guard structure.}
For either eye the positive visibility support width in eye coordinates is $(\alpha p_n+2(a+b))/[(g/D)\cos\theta]$. Even after expansion by two lookup steps, the gap to the shorter periodic separation between the eyes is positive. On active point assignments, point relative dominance is therefore unity. Guard's interval minimum is binary: it is one when the assigned eye stays visible throughout the interval, zero when this condition fails. No fractional Guard scores were found. In 3D-32 every distinct tested Guard drive also occurs in A-hard; four iPad phases at 10.5 mm have one of five Guard drives absent from A-hard. Binary scoring does not imply strict set inclusion. This property is specific to these modeled geometries.

\begin{figure*}[!t]
\centering
\includegraphics[width=452pt]{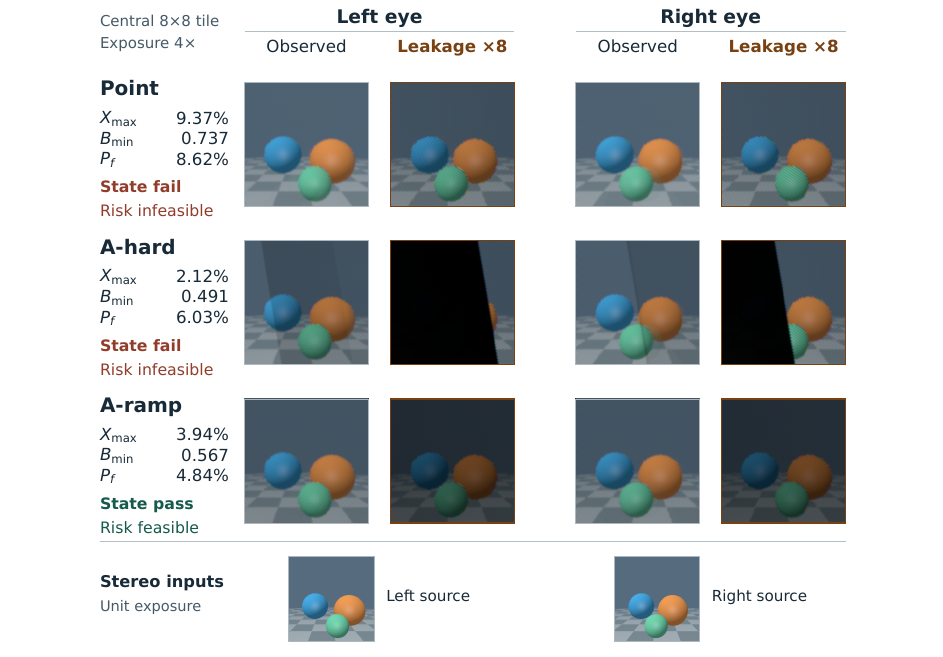}
\caption{Synthetic stereo observations under fixed drives. The central $256\times256$ panel pixels of the 3D-iPad geometrical-optics model are shown for both eyes at $\mu=0$ mm, $\sigma=10.5$ mm and $r=+20$ mm, without reoptimization of the larger region. A Gaussian display filter (SD $=1.5$ pixels) is applied independently to each RGB channel in linear light for illustration, not as a measured PSF. Observation panels use a common linear exposure of four; Leakage $\times8$ columns apply an additional factor of eight to leakage alone. Source insets use unit exposure without filtering. The labels $X_{\max}=X$ and $B_{\min}=B$ are the worse-eye ratios for the central $8\times8$ tile. The state check uses $X\leq5\%$ and $B\geq0.50$; the Gaussian check compares the separate conservative local failure probability (labeled $P_f$, evaluated as $P_{\rm out}$) with a 5\% budget.}
\label{fig:publication_observations}
\end{figure*}

\textbf{Illustrative stereo observations.}
Figure~\ref{fig:publication_observations} illustrates the fixed drives at one representative residual in the 3D-iPad model ($\mu=0$, $\sigma=10.5$ mm, $r=+20$ mm). We simulate the central $256\times256$ panel pixels in geometrical optics using synthetic stereo CG and the same selected rendering parameters, without optimizing the larger region. The numerical labels refer exclusively to the central $8\times8$ tile, not the displayed image region. Point exceeds the crosstalk limit, whereas the minimum-risk A-hard reference falls below the intended-signal floor despite its lower crosstalk; A-ramp satisfies both state requirements in this example. The separate conservative Gaussian risk check concerns the residual distribution, not this single state. The images illustrate the local model's signal--leakage trade-off; they do not establish spatial image-quality improvement, physical or perceptual performance, whole-panel feasibility, or runtime performance.

\section{Discussion}

The results distinguish three design decisions. First, the predicted optical phase sets the visibility structure and should be separated from residual uncertainty. Second, the saturating ramp on absolute visibility improves sampled tolerance and its phase range relative to the corresponding hard-threshold family at the nominal requirements. This finding is not a general benefit of every nonbinary attenuation function, as the A-power results show. Equal-normal-coordinate subpixels have identical geometric visibility, so intermediate class totals can in principle also be approximated by differing binary drives within a class. Such totals do not establish equivalent spatial structure or color appearance. The absolute score can generate candidates without the residual law; the risk evaluation can support offline design or adaptive selection. The fixed ramp example was selected after inspecting all phases, so its matched minimum sampled tolerance does not demonstrate independent generalization. It illustrates offline risk-informed parameter design; adaptive choice at a given predicted phase and residual law can instead improve mean signal and some phase-specific tolerances. Neither adaptive selection nor a distribution-dependent score is established as necessary for the observed worst-phase tolerance. Expected dominance retains conditional value under matched functions, particularly power, and modest paired signal improvements for ramp at 10.7 mm. No score or function is universally preferred by these comparisons.

Third, the success interval is a design variable. Direct fixed-interval optimization provides a benchmark for a specified interval and numerical objective; a parametrized candidate with a different success interval can exceed its objective. A broader chance-constrained drive-design problem may permit other intervals or disconnected success sets. This framework helps identify conditional operating regions, not global optical limits. The implementation cost of candidate evaluation and temporal drive changes remains open.

\section{Limitations}

Results are geometric simulations of two similar designs using a central $8\times8$-pixel (192-subpixel) tile. The optical alignment also varies with tile position across the panel. All-phase local feasibility does not imply simultaneous success across the panel: the latter requires the intersection of tile success events under the shared eye residual, not multiplication of independent probabilities. Whole-panel aggregate crosstalk would instead be a ratio of summed leakage and intended signals. Neither is evaluated. Straight rays, rectangular full-fill emitters and modeled phase offsets omit physical refraction, diffraction, scattering, spectral response, alignment and calibrated luminance.

The model uses a common horizontal residual and fixed IPD and viewing distance. Its single-state failure budget is conditional on tracking information and an assumed residual law. Physical crosstalk, photon-time residuals, temporal dependence, non-Gaussian errors, perceptual validity, image quality and real-time performance remain to be evaluated. The numerical results apply to the sampled phases, candidate parameters and residual levels in the interpolated local model. The sensitivity study varies engineering requirements rather than optical design parameters. The fixed ramp is a retrospectively selected design example, not an independent validation on unseen conditions. The nominal range reduction need not hold under changed requirements. The failure probability does not establish a temporal failure frequency or independence across frames.

\section{Conclusion}

We formulate eye-tracked rendering as phase-aware optical risk-constrained design and evaluate sampled feasibility using observer-wise crosstalk and intended-signal requirements. At the nominal requirements, saturating ramp attenuation of absolute visibility increases the minimum sampled residual tolerance by approximately 0.8 mm and reduces the phase-to-phase range of that tolerance by approximately 0.6 mm compared with its hard-threshold family in the two modeled designs. Distribution-dependent scoring offers conditional benefits but is not necessary for the observed expansion. The sampled minimum increases under all five tested requirements, but range reduction is not universal. A retrospectively chosen fixed ramp matches the nominal minimum, while adaptive choice improves mean signal at the two tested residual levels. Risk evaluation supports offline design and adaptive selection. Fixed-success-interval LP provides a complementary benchmark, not a global optimum. These findings support conditional rendering design within the local optical model; physical and temporal validation remain necessary.

\section{Acknowledgments}
This work received no external financial funding. RealImage Inc. provided in-kind support in the form of display hardware, optical design information, and existing rendering code.

OpenAI ChatGPT was used for research discussions and drafting/revision of the manuscript, including the mathematical formulation, evaluation description, results interpretation and discussion. OpenAI Codex was used to generate and revise analysis, figure-generation and manuscript-build code and to execute numerical and build verification workflows. Anthropic Claude provided author-commissioned pre-submission critiques and independent computational checks; these were not journal peer reviews.

\section{Competing Interests}
Takafumi Koike is the CEO and a shareholder of RealImage Inc. Kyosuke Yanagida declares no competing interests.

\section{Data and Code Availability}
The mathematical model, evaluation protocol, and reported results are described in the article. The exact device profiles and associated implementation and numerical records are retained in an access-controlled research archive. Detailed proprietary parameters and materials are not publicly released. Consequently, exact numerical reproduction of the device-specific results is not possible from the rounded parameters in Table~\ref{tab:phase_geometry} alone.

\noindent Corresponding author: Takafumi Koike (\href{mailto:takafumi@hosei.ac.jp}{takafumi@hosei.ac.jp}).

\bibliographystyle{IEEEtran}
\bibliography{bib/references}

\section{Author Biographies}
\noindent\textbf{Takafumi Koike} is a professor at the Faculty of Computer and Information Sciences, Hosei University, Japan, and a cofounder and CEO of RealImage Inc. He received the B.S. degree in physics from Tokyo Institute of Technology, and the M.E. and Ph.D. degrees from The University of Tokyo. His research interests include light field displays and cameras, computational displays, computer graphics, and extended reality. Contact him at takafumi@hosei.ac.jp.

\noindent\textbf{Kyosuke Yanagida} received the B.S. degree in Computer and Information Science from Seikei University in 2022 and the M.S. degree in Computer and Information Sciences from Hosei University in 2024. He is currently a doctoral course student at the Graduate School of Computer and Information Sciences, Hosei University.

\end{document}